\documentclass[prl,aps,twocolumn]{revtex4}
\usepackage{graphicx}
\usepackage{enumitem} 

\usepackage{amsmath}
\usepackage{color}
\newcommand{\gr}{$\gamma$-ray}

\def\be{\begin{equation}}
\def\ee{\end{equation}}

\def\d{{\rm d}}

\def\R{{\cal R}}

\begin{document}
\title{The origin of Galactic cosmic rays in a model with slow diffusion in the Galactic disk}

\author{A.~Neronov$^{1,2}$, Z.F.~Zhu$^1$, D.~Semikoz$^{1}$ and M.~Kachelrie\ss$^{3}$}

\affiliation{$^1$Université de Paris Cite, CNRS, Astroparticule et Cosmologie, F-75013 Paris, France}

\affiliation{$^2$Laboratory of Astrophysics, Ecole Polytechnique Federale de Lausanne, CH-1015 Lausanne, Switzerland}

\affiliation{$^3$Institutt for fysikk, NTNU, N-7491 Trondheim, Norway}

\begin{abstract} 
Gamma-ray observations and studies of cosmic ray (CR) transport suggest that CRs may propagate with a strongly suppressed diffusion coefficient in the Galactic disk. We show that this model provides a self-consistent solution to the problem of the origin of CRs up to the knee. The measured CR flux in this model is composed of contributions from identifiable sources within several hundred parsec distance from the Sun: The bulk of CRs may originate from supernovae in the Sco-Cen association that gave rise to the Local Bubble $\gtrsim 10$\,Myr ago, while the fluxes of nuclei up to the break at 15\,TV rigidity are dominated by the contribution from the latest star formation episode in this association. Further features in the proton and nuclei fluxes up to the knee as well at the TeV break in the electron spectrum can be induced by the Geminga and Monogem supernovae.  
\end{abstract}

\maketitle

\textbf{Introduction}. More than 110 years after the discovery of cosmic rays (CR)~\cite{Hess:1912srp}, their sources remain unidentified. 
Two longstanding candidates for the acceleration sites of CRs are individual supernovae~\cite{1934PNAS...20..259B} and superbubbles~\cite{1979ApJ...231...95M} formed by a large numbers of supernovae and stellar winds from their progenitors. The verification of these source candidates has been prevented by the fact that the turbulent Galactic magnetic field randomises the CR trajectories and leads to an almost isotropic CR intensity.  In
the conventional model of CR transport~\cite{Berezinsky:1990qxi,Blasi:2013rva,Kachelriess:2019oqu,Gabici:2019jvz}, one assumes that CRs are mostly injected in a thin Galactic disk of height $h$, diffusing into a halo of height $H\gg h$ with a uniform, energy-dependent diffusion coefficient both in the disk and halo,
\begin{equation}
\label{eq:D}
    D=D_*\left[\frac{\R}{10\mbox{ GV}}\right]^{\delta}, \ \ D_*\simeq 10^{28.5}\frac{\mbox{cm}^2}{\mbox{s}},
\end{equation}
where $\R$ is the CR rigidity and  $\delta\simeq 0.3-0.5$ is suggested by secondary-to-primary ratios like B/C~\cite{Strong:2007nh,Evoli:2008dv,AMS:2018tbl}. The diffusion of CRs is most often assumed to be isotropic, and the escaping particles spread across kiloparsec-scale regions along the Galactic plane, forming a rather uniform Galactic ``CR sea". Thousand(s) of sources that have been active within these regions during the CR escape time contribute to the CR flux at Earth, precluding the identification of individual sources and even source classes. 

Even though this model can successfully explain the abundances of secondary nuclei produced by interactions of CRs in the interstellar medium, the diffusion coefficient (\ref{eq:D}) is difficult to reconcile with particle transport studies using test-particle simulations in synthetic turbulent magnetic fields. The diffusion coefficient for CRs spreading in a turbulent magnetic field of strength $B$, with a Kolmogorov power spectrum and coherence length $\lambda_{B}$, is $D\propto\lambda_{B}^{2/3}\R^{1/3}/\left(eB\right)^{1/3}$ \cite{Giacinti:2017dgt}, with an estimate
\begin{equation}
\label{eq:theor}
    D\simeq 5\times 10^{26}\left[\frac{B}{5 \mu\mbox{G}}\right]^{-1/3}\left[\frac{\lambda_B}{10\mbox{ pc}}\right]^{2/3}\left[\frac{\R}{10\mbox{ GV}}\right]^{1/3}
{\rm cm}^2/{\rm s}
\end{equation} 
which is compatible with (\ref{eq:D}) only for $B\lesssim 10^{-10}$\,G, much smaller than the measured field in the disk. The estimate (\ref{eq:theor}) is instead consistent with $\gamma$-ray observations of molecular clouds around supernova remnants \cite{2009ApJ...707L.179F} and of TeV halos around pulsars \cite{2024ApJ...974..246A,HESS:2023sbf,Lopez-Coto:2017pbk} which observe  "suppressed" diffusion ($D_\ast\to D_0\simeq 10^{26.5}$cm$^2$/s in Eq.~(1)) close to sources in the Galactic disk. 

The fast, isotropic diffusion model
is also challenged in the halo above and below the Galactic disk, where an anisotropic spread of electrons and positrons from source(s) is observed in 
$\gamma$-ray data~\cite{LHAASO:2025fxd}. Such anisotropic diffusion is found in direct numerical modeling~\cite{Giacinti:2017dgt,Kleimenov:2026pjw} in the case when the turbulent magnetic field component becomes sub-dominant or comparable to the regular field. This may be the case in the halo, where no forcing of turbulence occurs. This picture is supported by recent models of the regular and turbulent Galactic magnetic fields: Ref.~\cite{Unger:2026yau} found based on an analysis of synchrotron emission data that  the random field is confined in a thin disk~\cite{Unger:2026yau},  while Ref.~\cite{Becker:2024aqj}
argued that at least locally slow, isotropic diffusion in the disk together with anisotropic diffusion in a halo is required.

In this {\em letter\/} and in a companion paper \cite{secondaries}, we explore a scenario where the diffusion coefficient is at the level (\ref{eq:theor}) in large parts of the Galactic disk, where turbulence is forced by star formation activity, and in particular in our local neighborhood. We demonstrate that such a  model can explain a range of CR spectral features, including different slopes of proton and nuclei rigidity spectra, the hardening of these spectra  above $\sim 0.3$\,TV rigidity \cite{2011Sci...332...69A} and the "bump" at $\simeq 14$\,TV \cite{DAMPE:2019gys,LHAASO:2025byy,CALET:2022vro}, the knee of CR spectrum \cite{LHAASO:2024knt}, the fact that the spectra of positrons and antiprotons follow the proton spectrum in the 0.1~TeV energy range with flux ratio $\Phi_{e^+}/\Phi_{\bar p}\simeq 2$ \cite{Aguilar:2016kxd}, the softening breaks of the electron spectrum at 1\,TV  \cite{DAMPE:2017fbg,CALET:2023emo} and of the positron spectrum at $\simeq 0.3$~TeV~\cite{AMS_electron,AMS_positron,Aguilar:2016kxd}. We show that the small number of sources contributing to the local CR flux also suggests their identification. 

\textbf{Slow CR diffusion model.}
We assume that the "effective" diffusion coefficient is given by Eq.~(\ref{eq:D}) with $D_\ast\to D_0$ in the Galactic disk. Such slow effective diffusion may occur in an inhomogeneous medium with a moderate volume filling factor of slow diffusion regions~\cite{Ewart_2025,Jacobs:2023zch}. Then, diffusion leads to the slow escape of CRs from the disk on the time scale $t_{d}=h^2/(2D)$
\begin{equation}
\label{eq:tdisk}
    t_{d}\simeq 
    11\left[\frac{h}{150\,{\rm pc}}\right]^2\left[\frac{D_0}{10^{26.5}\,{\rm cm}^2/\,{\rm s}}\right]^{-1}\left[\frac{\R}{10\,{\rm GV}}\right]^{-1/3}
    \,{\rm Myr}.
\end{equation}
The recent observation of an anisotropic spread of particles around a source along the direction of magnetic field in the halo, with major-to-minor source size ratio $R_{||}/R_{\bot}\propto \sqrt{D_{||}/D_{\bot}}\gtrsim 10$  \cite{LHAASO:2025fxd}, 
is consistent with anisotropic diffusion where the diffusion coefficients $D_{||}$, $D_\bot$ in orthogonal directions differ by two orders of magnitude \cite{Kleimenov:2026pjw}. The dominance of the regular magnetic field in the halo is supported by Faraday rotation and synchrotron data \cite{1997A&A...322...98H,Han:1999vi,Pshirkov:2011um,Jansson:2012pc,Han2024,Unger:2023lob,Korochkin:2024yit}.
If particles diffuse in the halo along magnetic field lines inclined at an angle $\alpha$ to the Galactic plane, the time scale of escape from the halo is $t_{h}=H^2/(2D_{||}\sin^2\alpha)=H^2/(2D_h\sin^2\alpha)$, where $D_h=D_{||}\sin^2\alpha\simeq D$. Numerically, $t_h$  can be comparable to the escape time from the disk. The overall escape time is then $\tau_{\rm esc}\simeq t_d+t_h$.  

Data on the abundance of secondary elements in the CR flux suggest that 10\,GeV CRs cross around $X\simeq (10-20)$\,g/cm$^2$ of matter \cite{2016PhRvL.117w1102A,DAMPE:2022jgy}. Assuming as average gas density $n_d\simeq 0.5$\,cm$^3$ in the thin disk and an average atomic number $A\simeq 1.4$, one can find an upper bound on the scale height of the disk, $h\lesssim 150[D_0/(10^{26.5}\mbox{ cm}^2/{\rm s})]^{1/2}$\,pc from the requirement that the grammage accumulated along the CR path $X_d=ct_d Am_p n_d$ ($c$ is the speed of light, $m_p$ is proton mass) satisfies $X_d\le X$. This constraint is consistent with measurements of the thickness of the gaseous Galactic disk~\cite{Kalberla2009}. 



\begin{figure}
    \includegraphics[width=\columnwidth]{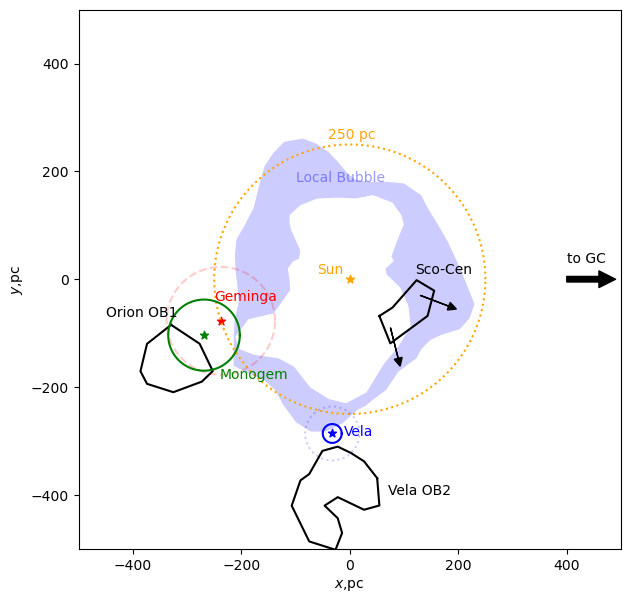}
    \caption{Map of solar neighborhood showing the position of the Sun (orange star),
    the region within 250\,pc around the Sun (orange circle), the boundary of the Local Bubble~\cite{2022Natur.601..334Z} as blue shaded region, and
    regions with high star formation rate (black contours)~\cite{2025MNRAS.538.1367Q}. 
    Thin arrows show the direction of motion of Sco-Cen~\cite{2022Natur.601..334Z},
    a thick arrow the direction toward the Galactic center.
    Locations and extent of the three most recent nearby supernovae, Vela, Monogem and Geminga, are shown by blue, green and red circles with stars in their centers.}
    \label{fig:chart}
\end{figure}

In our slow diffusion model,  CRs do not spread by more than $r\sim h$ in the Galactic disk around their source (see Supplemental Material). Sources like supernova remnants can be extended on their own, releasing CRs across regions that can be $r_s\sim 10^2$~pc size. This 
suggests that sources within $R\sim (h+r_s)\sim 250$~pc distance from the Sun influence the locally observed CR flux.   One can  estimate the number of such sources  from  the local supernova rate  $\dot N_{SN}= 6.6_{-0.6}^{+2.6}\times 10^{-6}\mbox{ kpc}^{-2}\mbox{ yr}^{-1}$ \cite{2025MNRAS.538.1367Q}.
The number of supernovae accumulated within a distance $R$ on a time scale $t\sim t_d$ is $N=\dot N_{SN}(\pi R^2)t$,
\be
\label{eq:nsources}
    N\simeq14\left[\frac{R}{250\,\mbox{pc}}\right]^2\left[\frac{h}{150\,\mbox{pc}}\right]^2 
    \left[\frac{10^{26.5}\,\mbox{cm}^2/{\rm s}}{D_0}\right]\left[\frac{10\,\mbox{GV}}{\R}\right]^{1/3} .
\ee
It drops to $N\lesssim 1$ above $10$\,TeV. Assuming that each supernova injects ${\cal E}\sim 10^{50}$\,erg in high-energy particles, one finds an estimate for the CR energy density $\rho_{\rm CR}\sim N{\cal E}/(2h\pi (h+r_s)^2)\simeq 1$~eV/cm$^3$ for the reference values considered here, consistent with the measured CR energy density~\cite{Neronov:2017lqd}.

\begin{figure}
    \centering
    \includegraphics[width=\linewidth]{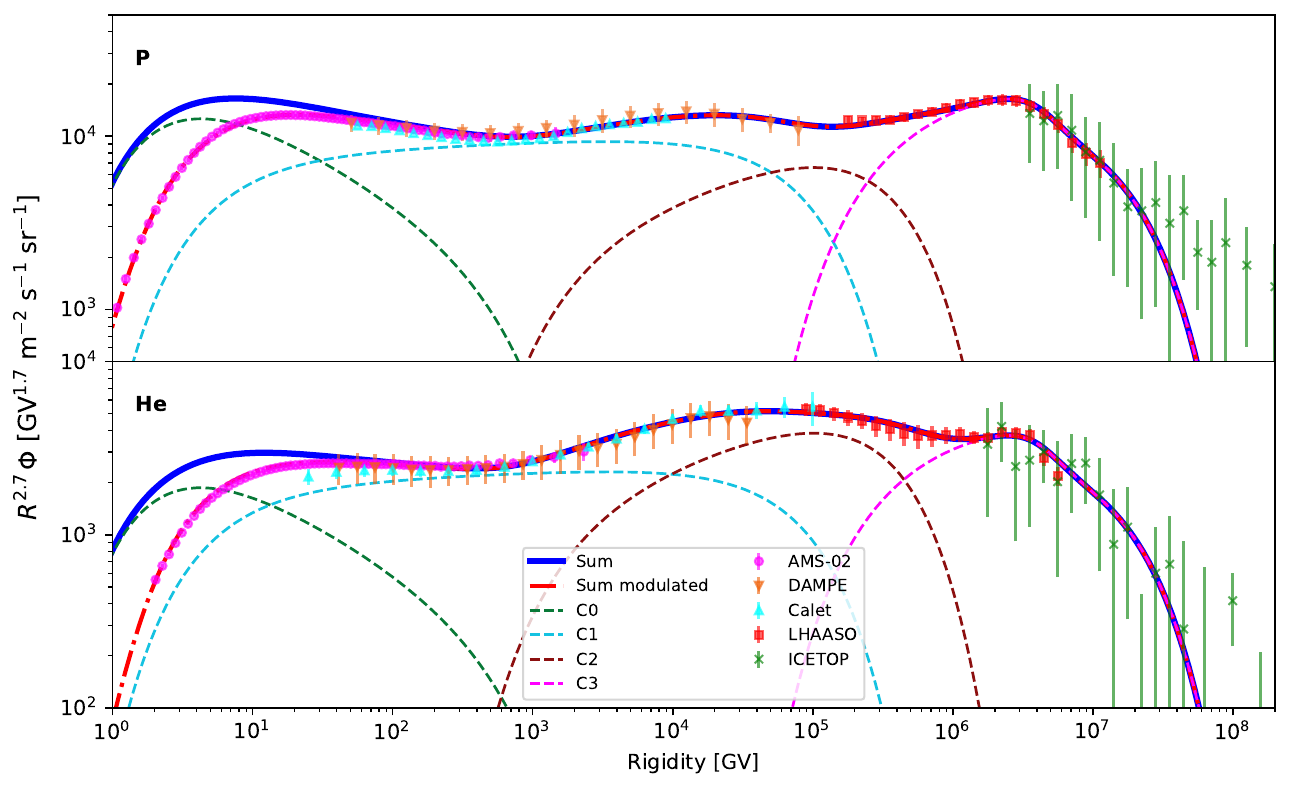}
    \caption{Fit to the CR proton (top) and helium (bottom) data using four Peters cycles. Data are from AMS-02~\cite{AMS02_light}, DAMPE~\cite{DAMPE:2019gys,DAMPE:2022jgy}, CALET\cite{CALET:2022vro,CALET:2023nif}, LHAASO~\cite{LHAASO:2025byy,LHAASO_helium} and IceTop~\cite{icecubecrnuclei}. Green, cyan, brown and magenta lines are for the four cycles, blue line is the total flux, red line is the total flux with account of solar modulation. }
    \label{fig:spectrum1}
\end{figure}

If the number of sources contributing to the local CR flux is small, peculiarities of the spectra of individual sources can be visible in the observed CR spectrum.  The acceleration and propagation of CRs produce the same spectra of different particles as a function of rigidity. If these spectra are only moderately transformed by interactions during the CR residence time in the interstellar medium (which is the case for protons and helium nuclei), the contribution  of a specific source can be expressed in terms of a Peters' cycle~\cite{Peters1961}, i.e.\ a fixed spectral template  for the spectra of different species. It is indeed possible to find a fit of proton and helium spectra within the Peters' cycles framework, as shown in Fig.~\ref{fig:spectrum1}. A good (but not unique) fit of the observed spectral features requires at least four cycles ({\bf c0}-{\bf c3}) (see \cite{secondaries} for details). In the context of the propagation model considered here, these cycles represent the contributions of a small number of individual events of injection of CRs in the Solar neighborhood. These events should have happened over the time scale given by Eq.~(\ref{eq:tdisk}) and hence they should be associated to the recent star-formation activity in the local Galaxy.

\textbf{Local Bubble supernovae at the sources of the bulk of the CR flux.}
Fig. \ref{fig:chart} shows the locations of nearby regions with high star formation rate, traced by requiring an OB star density in excess of 0.014\,pc$^{-2}$  \cite{2025MNRAS.538.1367Q}. The supernova rate is increased by at least a factor of 2 in these regions, compared to the disk surface-average rate within 1\,kpc from the Sun. The Sco-Cen association is the only such region within the distance $\sim 250$\,pc. Thin black arrows in Fig. \ref{fig:chart} show the direction of motion of Sco-Cen, diverging from a central point close to the current location of the Sun \cite{2022Natur.601..334Z}. Some 15--20 supernovae at this location occurred 10-15~Myr ago and produced the Local Bubble, shown by the blue shading in Fig. \ref{fig:chart} \cite{Benitez:2002jt,Breitschwerdt2016,2022Natur.601..334Z}. The timing of these supernovae is consistent with the escape time of GV CRs and hence, within the slow diffusion model, this event should have provided the bulk of CRs forming the {\bf c0} component in Fig.~\ref{fig:spectrum1}. This association does not rule out a possibility that further supernovae contribute to the {\bf c0} cycle, but their contribution would be sub-dominant.

\begin{figure}
    \centering
    \includegraphics[width=\linewidth]{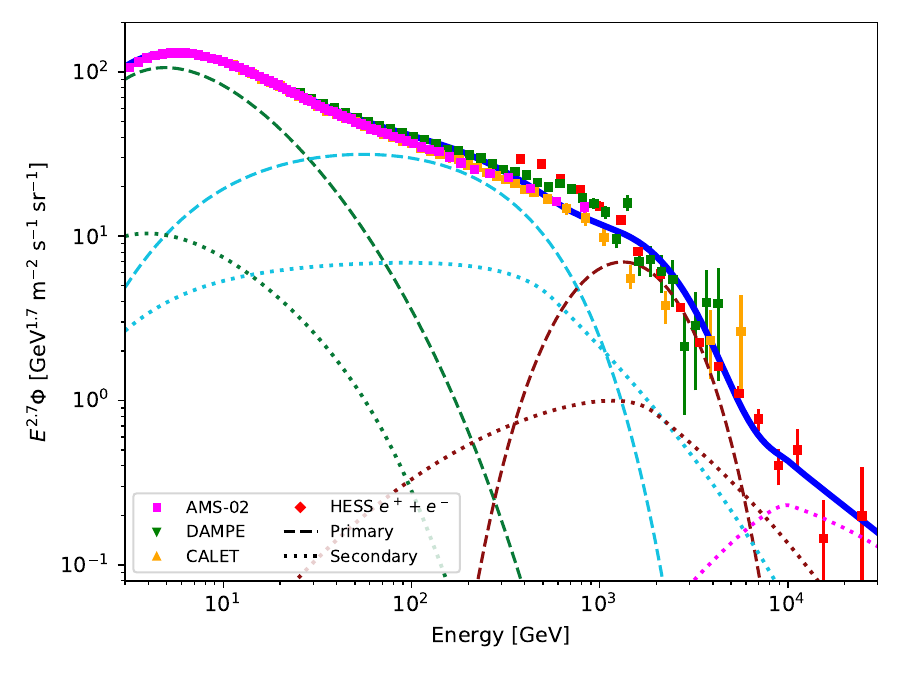}
    \caption{Electron plus positron spectrum measurements by AMS-02~\cite{AMS_electron,AMS_positron}, CALET~\cite{CALET:2023emo}, DAMPE \cite{DAMPE:2017fbg} and HESS~\cite{HESS:2024etj}, compared to the Peters' cycles model prediction for the source associations discussed in the text. Color code is the same as in Fig. \ref{fig:spectrum1}. Dashed and dotted lines show contributions from primary electrons and secondary electrons and positrons from different cycles.}
    \label{fig:electron-positron}
\end{figure}

\textbf{TV spectral features 
from the last star formation episode in Sco-Cen.}
\label{sec:electron}
The rate of star-formation activity in Sco-Cen is not constant in time, but rather is concentrated in episodes 15, 10, 6 and 2\,Myr ago \cite{2022Natur.601..334Z,Breitschwerdt2016}.   The last activity period of Sco-Cen has probably produced supernova(e) within $\sim 100$\,pc from Earth that deposited $^{60}$Fe  in deep ocean sediments \cite{2016ApJ...827...48F}. The time of this last episode is comparable to the time of escape of CRs with TV rigidity from the disk (\ref{eq:tdisk}). Only $N\sim 1$ source(s) contributes to the TV flux  (\ref{eq:nsources}). The dominance of a single source is also favored by a plateau in the CR dipole anisotropy~\cite{Savchenko:2015dha}.  The last  episode of activity of Sco-Cen is naturally identified with this single source of the {\bf c1} cycle seen in Fig.~\ref{fig:spectrum1}, based on the space distribution and timing information of star formation. 
Having estimated the age of {\bf c1} allows us to calculate the spectrum of secondary nuclei and the secondary-to-primary ratios such as B/C, as suggested in Ref.~\cite{Kachelriess:2015oua,Kachelriess:2018ser} and re-iterated with the most recent data in the accompanying paper \cite{secondaries}. 
CRs belonging to {\bf c1} have crossed an approximately fixed interstellar matter column density,  $X\sim 1-2$~g/cm$^2$, in 1-2\,Myr time since injection.  CR interactions with the interstellar matter result in production of secondary electrons and positrons. The fixed time since injection can explain \cite{Kachelriess:2015oua,Kachelriess:2018ser,Graziani:2017fol,Weng:2020zmr,secondaries} a break  in the positron spectrum at $E_e\sim 0.3$~TeV, found by AMS-02 \cite{AMS_positron}. This feature (visible in the secondary electron-positron flux of {\bf c1} in Fig. \ref{fig:electron-positron}) is due to cooling on the time scale 
\begin{equation}
\label{eq:tcool}
    t_{c}\simeq 1\left[\frac{E_e}{0.3\mbox{ TeV}}\right]^{-1}\left[\frac{U}{1\mbox{ eV/cm}^3}\right]^{-1}\mbox{ Myr},
\end{equation}
due to radiative energy losses~\cite{Kachelriess:2015oua,Kachelriess:2018ser} ($U$ is the sum of energy densities of local interstellar radiation \cite{2008AAS...212.1810P}  and magnetic fields). 

\textbf{TeV electrons from Geminga and Monogem supernovae.}
TeV electrons are cooled on a somewhat shorter, $t_c\sim 0.3$~Myr, time scale (\ref{eq:tcool}). During this time, electrons can only spread  to the distance $R_{cool}=\sqrt{6Dt_{c}}\simeq 10^2$~pc. This time scale is also comparable to the lifetime of supernova remnants that can expand up to $r_s\sim 10^2$~pc on such time scale.  Hence, the observed electrons should come from a source that has been active over the last 300\,kyr within $\sim 250$\,pc from the Sun.

Three sources within this distance are known to have been active within the last 0.3\,Myr:
Vela, $t\sim 10^4$~yr, $R\simeq 250\pm 30$~pc \cite{1999ApJ...515L..25C}, Geminga, $t\simeq 0.3$~Myr $R\simeq 250_{-62}^{+120}$~pc \cite{2007Ap&SS.308..225F}, and Monogem, $t\simeq 0.1$~Myr, $R\simeq 288\pm 30$~pc \cite{Brisken:2003hs}.
The positions of these sources at the outskirts of the next-to-nearest active star forming regions Orion OB1 and Vela OB2 are shown in Fig. \ref{fig:chart}. 
The Vela and Monogem pulsars are in the centers of the Vela and 
Monogem Ring supernova remnants that are still visible on the sky, with angular sizes $\sim 8^\circ$ for Vela and 
$\sim 25^\circ$ for the Monogem Ring. The physical extents of the remnants ($R_m\simeq 64$\,pc for Monogem and $R_v\simeq 18$\,pc for Vela) are shown in the chart of Fig.~\ref{fig:chart}. The remnant of the older Geminga supernova has not been yet firmly identified, but the location of the supernova shell center can be reconstructed by tracing back the trajectory of the Geminga pulsar~\cite{Pellizza:2005tra}. It is shown as the center of $r_s=100$\,pc circle by the red dashed line in Fig.~\ref{fig:chart}. The geometry of the system suggests that the Geminga and Monogem remnants overlap so that high-energy particles from Monogem spread into the Geminga region.  From Fig.~\ref{fig:chart} one can see that the Geminga region is overflowing into the Local Bubble. Interactions between the three objects may result in a complex pattern of CR propagation in the local Galactic environment of the Sun. 

Assuming that the total energy  ${\cal E}_e\sim \kappa_e{\cal E},\ \kappa_e\sim 10^{-2}$, has been injected in electrons by Geminga and Monogem across their supernova shell(s) and further advanced by diffusion, the Gaussian tail of the electron particle distribution provides as electron density at the position of the Earth $10^{-3}\rho_0<\rho<4\times 0.07\rho_0\sim 10^{-5}$~eV/cm$^3$, where $\rho_0={\cal E}_e/(4\pi D_{d}t)^{3/2}$ (the numerical estimate assumes that  ${\cal E}_e\sim 10^{48}$~erg energy injected  into a $E^{-2}$ type spectrum  between  MeV to 100 TeV). The electron flux corresponding to this energy density, $f_{e,g}=c\rho/(4\pi)\sim 0.1$~GeV/(m$^2$ s sr), is comparable to the observed TeV electron flux, as shown by the dashed brown line for the {\bf c2} component in Fig. \ref{fig:electron-positron}. This figure shows a fit of the total electron plus positron spectrum measurements with primary electrons (dashed lines) and secondary electrons and positrons (dotted lines) form the four cycles. The electron injection spectra follow the cycle templates renormalized by a factor $\kappa_e$ with respect to the proton flux, while the secondary fluxes are calculated using AAFrag \cite{aafrag,aafrag_python}, see Ref.~\cite{secondaries} for details. The grammage and cooling break or cut-off energy are calculated using the knowledge of the age of each cycle.

\textbf{10 TV-10 PV flux  from Geminga and Monogem.}
If Geminga and Monogem provide an $O(1)$ fraction of the TeV electron flux, they should inevitably give a sizable contribution to the nuclei CR fluxes. The nuclear CR flux should be $\kappa_e^{-1}$ times higher than the electron flux at 1\,TeV, naturally matching the flux of the {\bf c2} component in Fig. \ref{fig:spectrum1}.  
The fractional contributions of the two sources to the nuclei fluxes grow with energy because the size of the CR bubble around the sources gets larger at higher energies. The identification of the {\bf c2} and {\bf c3} components with Geminga and Monogem fixes their ages and determines the grammage crossed by primary CRs. This grammage determines the fluxes of secondary electrons and positrons as shown by the brown and magenta dotted lines in Fig. \ref{fig:electron-positron}, see Ref.~\cite{secondaries} for details. 

PeV protons from Geminga are just about to escape, cf. with Eq.~(\ref{eq:tdisk}), while protons injected by Monogem are still fully contained in the Galactic disk. Such protons are spread over a region of the size $\sim (r_s+h)\sim 250$~pc across the Galactic plane. The Sun is currently close to the boundary of this region. Thus, CRs from the Geminga-Monogem region are natural candidate for the explanation of the knee in the CR spectrum at $\simeq 4$\,PV \cite{LHAASO_helium,LHAASO:2025byy}.  As it is mentioned above, the Monogem supernova most probably expands into the Geminga region (Fig. \ref{fig:chart}) and its PeV CRs may come as close to the Sun as those of Geminga.  Monogem has been previously proposed as the source contributing to the knee in Refs.~\cite{Erlykin:2004ku,Thorsett:2003xy}. Note that in our  slow diffusion model, the Vela supernova does not contribute to the locally measured CR flux, because even  particles with rigidities as high as PV diffuse by only $\sim 20$\,pc, not enough to reach the Solar system.

\textbf{Discussion.} The arguments presented above show that the phenomenological Peters' cycles model of CR proton and helium spectra provides a consistent explanation of the features observed in these spectra. This phenomenological model corresponds to a CR propagation model with slow diffusion in the Galactic disk, which enables the identification of CR sources. This identification is possible via matching time information of known recent nearby star-formation activity that leads to specific CR injection events with time-sensitive features in the spectra of CRs. The observed CR spectral features can be explained by contributions from at least four identifiable CR injection events in the Solar neighborhood: by the  episode that resulted in the creation of the Local Bubble, by the last star formation episode in the Sco-Cen association as well as by two individual more recent supernovae: Geminga and Monogem. 

Such an explicit source identification provides, in the framework of the slow-diffusion model, a solution to the problem of the origin of CRs with energies up to the knee. This solution can be verified and refined in the nearest future, using upcoming \gr\ and CR data, by a study of diffuse emission ad mid- and high Galactic latitudes~\cite{Neronov:2018ibl,Kovalev:2022izi},  by measurements of heavier CR nuclei up to the rigidity range of the knee, with LHAASO \cite{Yin:2023aE} and  space-based detectors like HERD \cite{HERD:2014bpk}, as well via extension of measurements of secondary CR flux components (positron, antiproton, secondary nuclei) to higher energies with upgraded AMS-02 \cite{Lubelsmeyer:2011zz}. It is possible that our set of sources (or CR injection episodes) is not complete, or contributions of specific sources are over/under-estimated. The detection of more refined features in the spectra of CR components may reveal imprints of further individual sources or split the source groups represented by the {\bf c0, c1} Peters' cycles into individual sources. In this respect, our analysis provides a framework for a more refined source analysis. The better modeling of CR spectral features enabled by this framework is also useful in the context of constraining possible features produced by unconventional processes, such as dark matter annihilation~\cite{2021PhR...894....1A}.   

\textbf{Acknowledgments.} We would like to thank S.~Gabici, G.~Giacinti and M.~Lemoine for useful discussions. This work is partially supported by LabEX UnivEarthS grant.  

\bibliography{refs_prl} 

\clearpage

\section*{Supplementary Material}

\subsection*{CR propagation model with slow diffusion in the Galactic disk}

We consider a model where CRs are injected in the Galactic plane, $z=0$, into a interstellar medium with diffusion coefficients $D_{d}$ in the Galactic disk region at $|z|<h$ and $D_{||},D_{\bot}\sim D_d$  in the Galactic halo at $h<|z|<H$. The parallel and perpendicular diffusion coefficients are along and across  magnetic field lines in the halo. Particles escape from the halo as soon as they reach $|z|=H$.  

The diffusion equation is 
\begin{equation}
\label{eq:3d}
\frac{\partial n}{\partial t}=\frac{\partial}{\partial x^i}\left(\textbf{D}_{ij}\frac{\partial n}{\partial x^j}\right)+Q,
\end{equation}
where $n$ is particle concentration and $Q$ is the source term. It reduces to an one-dimensional diffusion equation 
\begin{equation}
\label{eq:1d}
\frac{\partial n}{\partial t}=\frac{\partial}{\partial z}\left(D_z(z)\frac{\partial n}{\partial z}\right)\qquad
D_z=
\begin{cases}
D_{d}, & |z|<h,\\ 
D_{h}, & h<|z|<H
\end{cases}
\end{equation}
if CRs are injected homogeneously over the $xy$ plane, so that $n=n(t,z)$. If the magnetic field is inclined at an angle $\alpha$ with respect to $z$ axis, the halo diffusion coefficient is $D_h\simeq D_{||}\cos^2\alpha$. 

The stationary version of Eq. (\ref{eq:1d}) in the $z>0$ domain is
\be
\frac{d}{d z}\left( D_z(z) \frac{d n}{d z}\right) = 0 .
\ee
This equation can be solved for arbitrary $D(z)$. Integrating twice gives
\be
n(z) = -j_0 \int_0^z\frac{d z'}{D_z(z')} +  {\rm const.}
\ee
We associate the two integration constants to the density and flux on the $z=0$ plane,
$n(0)=n_0$ and $j(0)=j_0$.  Then
\be
n(x) = n_0 -j_0 \int_0^z\frac{\d z'}{D_z(z')}  .
\ee
Alternatively, we can trade $j_0$ against a second condition on the
density, e.g.\ a free escape boundary, $n(H)=0$.

For $D_z(z)=D_0={\rm const.}$ up to $H$, zero outside, the solution for $z<H$ is 
\be
n(z) = n_0 -  \frac{zj_0}{D_0} .
\ee
For a free-escape boundary, $n(H)=0$, it follows $j_0=n_0D_0/H$ and
\be
n(z) = n_0(1-z/H).
\ee
For a two-zone model with $D_d$ up to $h$, and $D_h$ up to $H$
\be
n(z)=
\begin{cases}
  n_0 -j_0z/D_d, \qquad\qquad\text{for}\quad z<h\\
  n_0 -j_0 [h/D_d + (z-h)/D_h],     \quad\text{for}\quad h<z<H
\end{cases}
\ee
Imposing a free-escape boundary at $H$, i.e.\ $n(H)=0$, gives
$$
 j_0 = n_0/[h/D_d + (H-h)/D_h] .
$$
Thus for $z<h$, the solution is
\be
 n(z)= n_0 \left[ 1- \frac{z}{h+(H-h)D_d/D_h} \right].
\ee
and for $z>h$,
\be
n(z)= n_0 \left[ 1- \frac{h}{h+(H-h)D_d/D_h}
  - \frac{z-h}{hD_h/D_d+(H-h)}
  \right].
\ee

We define the time $\tau$ spent in the disk and halo as
\be
\dot N_{\rm esc} = \frac{N_d}{\tau_d} = \frac{N_h}{\tau_h} ,
\ee
where $\dot N_{\rm esc}$ is the escape rate of particles and $N_i$ the
total number of particles in the disk and halo, respectively.
Dividing by the area $A$ of the disk and halo with $\dot N_{\rm esc} = Aj_0$
gives
\be
 j_0 = \frac{\int_0^h\d z\, n(z)}{\tau_d} =\frac{\int_h^H\d z\, n(z)}{\tau_h} .
\ee
The fraction $f_d$ of time spent in the disk is
\begin{eqnarray}
&& f_d = \frac{\tau_d}{\tau_d+\tau_h} =\frac{\int_0^h\d z\, n(z)}{\int_0^H\d z\, n(z)}=\\
&&\frac{2D_dh(H-h)+D_hh^2}{(D_h-D_d)h^2+D_dH^2}\simeq \frac{2D_dhH+D_hh^2}{D_hh^2+D_dH^2}\nonumber
\end{eqnarray}
Assuming $D_d\sim 10^{-2}D_h$, $h\sim 0.1H$, one can find that particles spend half of their residence time in the Galactic disk.  Roughly half of cosmic ray particles resides in the disk and the average density of cosmic rays in the disk is approximately ten times higher compared to the halo.  
  
The diffusion equation (\ref{eq:3d}) also has an analytical solution in a toy model of instantaneous injection from a point source in the case of magnetic field in the halo aligned with $z$ axis, $\alpha=0$. Considering $D_\bot=D_d$ and  using as ansatz $n=n_{xy}(t,x,y)n_z(t,z)$, the solution can be found via separation of variables. The function $n_{xy}$ is the Green function of the 2-dimensional diffusion equation,
\begin{equation}
n_{xy}=\frac{1}{4\pi D_d t}\exp\left(-\frac{x^2+y^2}{4D_dt}\right)
\end{equation}
 while $n_z$ satisfies the equation (\ref{eq:1d}). This equation can be solved considering junction conditions at the disk-halo boundary, continuity of $n_z$ and of $D_z\partial n/\partial z$. Consider first a simpler case of single boundary at $z=h$. In this case the solution in the region $z<h$ is 
\begin{equation}
    n_z(z)=\frac{A}{\sqrt{4\pi D_d t}}\left[\exp\left(-\frac{z^2}{4D_dt}\right)+R\exp\left(-\frac{(z-2h)^2}{4D_dt}\right)\right]
\end{equation}
with the normalization coefficient $A$ and the reflection coefficient
\begin{equation}
    R=\frac{\sqrt{D_d}-\sqrt{D_h}}{\sqrt{D_d}+\sqrt{D_h}}\simeq -1.
\end{equation}
In the region $z>h$, the solution is 
\begin{eqnarray}
    &&n_z(z)=\frac{A}{\sqrt{\pi t}(\sqrt{D_d}+\sqrt{D_h})}\\
    &&\times\exp\left(-\frac{1}{4t} \left[\frac{h}{\sqrt{D_d}}+\frac{z-h}{\sqrt{D_h}}\right]^2\right).\nonumber
\end{eqnarray}
The solution in the $z>h$ region describes the flow of particles transmitted through the surface $z=h$, with a delay, related to the slower diffusion in the $z<h$ region. At $z\simeq h$, the solution only starts to deviate from zero at the time $t\gtrsim h^2/D_d$. The solution in $z<h$ region describes the spread of particles in the medium with slow diffusion coefficient, with a faster drain at the $z=h$ surface, caused by faster diffusion beyond $z=h$. This drain is represented by an additional negative source at a position reflected with respect to the $z=h$ surface.

Adding a transition surface at $z=-h$ results in a solution with infinitely many reflections and transmissions through the $z=\pm h$ surfaces. In the case $H\rightarrow \infty$ and the source at $z=0$, the solution in the region $|z|<h$ becomes
\begin{equation}
\label{eq:n_disk}
    n_z=\sum_{n=-\infty}^{\infty}\frac{AR^{|n|}}{\sqrt{4\pi D_d t} }\exp\left(-\frac{(z-2nh)^2}{4D_dt}\right)
\end{equation}
while in the regions $|z|>h$ the solution is
\begin{eqnarray}
\label{eq:n_halo}
    &&n_z(z)=\sum_{n=0}^\infty \frac{AR^n}{\sqrt{\pi t}(\sqrt{D_d}+\sqrt{D_h})}\\
    &&\exp\left(-\frac{1}{4t}\left[\frac{(2n+1)h}{\sqrt{D_d}}+\frac{|z|-h}{\sqrt{D_h}}\right]^2\right).\nonumber
\end{eqnarray}

\begin{figure}
    \includegraphics[width=\columnwidth]{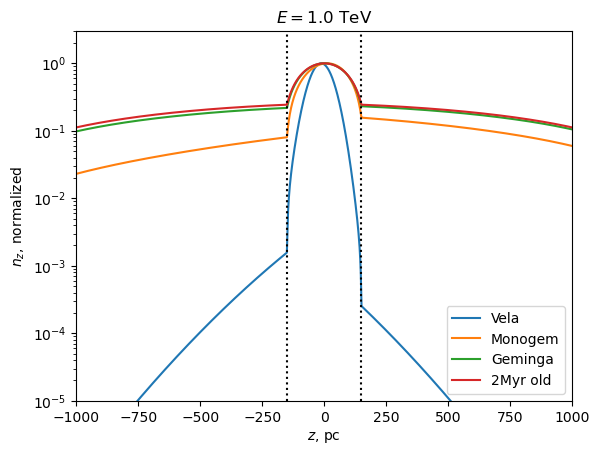}
    \caption{$n_z$ profiles for a set of instant point sources with ages corresponding to the most recent supernovae in the local Galaxy.}
    \label{fig:profiles}
\end{figure}

A closed form of the solution in the form of a series can be written also for $H<\infty$ and for a source at $z_s\ne 0$, however this expression is bulky. In practice, it is more straightforward to solve Eq.~(\ref{eq:1d}) numerically.  As an example, Fig.~\ref{fig:profiles} shows the function $n_z$ for sources with ages and $z$ positions of the most recent supernovae in the Solar neighborhood. Vela is the youngest source and TeV CRs from the source are still mostly contained in the Galactic disk. For other sources, Monogem Geminga and the nearest 2\,Myr old supernova in the Sco-Cen association, CRs are diffusing out of the disk through the halo. One can see that in spite of the difference in age between Geminga and the 2\,Myr old supernova, the density profiles along the $z$ direction are nearly identical for the two sources (only the normalization decreases in time). The Monogem density profile is in a transition toward this steady shape.

\subsection*{Peters' cycles in the slow-diffusion model}

\begin{figure}
    \includegraphics[width=\columnwidth]{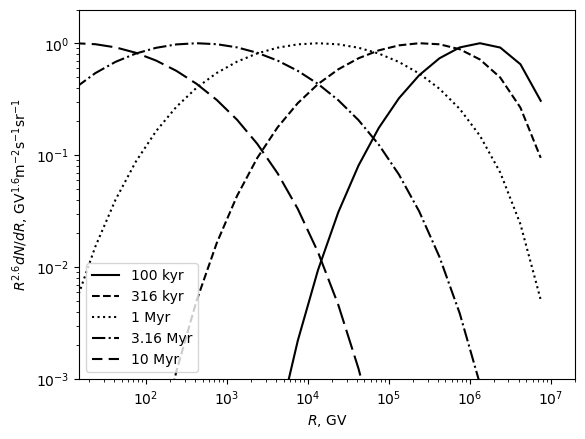}
    \caption{Rigidity spectra of CRs from an instantaneous point sources of different ages at a distance 150\,pc. }
    \label{fig:spectra}
\end{figure}

The existence of Peters' cycles in the CR spectrum measured at a specific location within the Galactic disk can be demonstrated in a development of the toy model of injection from a point source, described above. Figure\ref{fig:spectra} shows the evolution of the CR spectrum from a point source at fixed distance (150\,pc) as a function of time since injection. The intrinsic spectrum of the source is assumed to be a power-law with the slope $\Gamma=2.3$ and an exponential cut-off at $R=4$\,PV. As expected, the highest energy CRs reach the observer earlier and the source contributes to the flux in the rigidity range of the knee some 100\,kyr after explosion. Later on, the highest energy CRs start to escape and the source contribution to the CR flux shifts from higher to lower energies. One can notice that the spectral shape follows a pre-defined template shifting to lower and lower rigidity, except for the initial period, when the high-energy cut-off in the injection spectrum influences the spectral shape.  

\begin{figure}
    \includegraphics[width=\columnwidth]{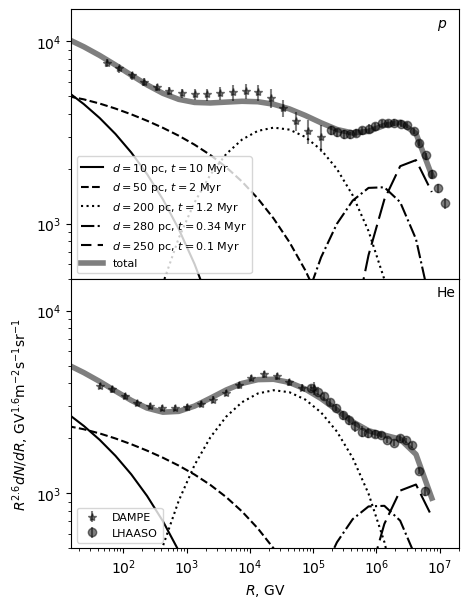}
    \caption{Model of local proton and helium spectra with Peters' cycles represented by point sources of different ages at different distances, within the toy model considered in the text.  }
    \label{fig:diffusion}
\end{figure}

Choosing a set of sources of different ages at different distances defines a set of Peters' cycles that can be used to fit the spectra of CR nuclei, in the same way as in the phenomenological Peters' cycle model considered in the main text. An example of such fit is shown in Fig.~\ref{fig:diffusion}. The parameters of this fit are highly degenerate, so that various combinations of ages and distances for multiple possible choice of sets of sources can fit the data. The last star-formation episode of the Sco-Cen association is represented by the 1.2 and 2~\,Myr sources, with the 2\,Myr old source explicitly separated from the overall contribution of the last star formation episode in Sco-Cen, to represent the supernova that has deposited $^{60}$Fe  in the deep ocean crust. The lowest rigidity cycle represented by a 10\,Myr old source is a proxy for past star-formation episodes in Sco-Cen association. 

This toy model illustrates how Peters' cycles may emerge in the spectra of CR nuclei. In a more realistic model, the injection of CRs from extended supernova remnant shells and peculiarities of the local interstellar medium (like the influence of the Local Bubble, the structure of interstellar magnetic field) should be considered.


\clearpage 

%

\end{document}